\pdfoutput=1
\documentclass[pdflatex,sn-basic]{sn-jnl}
\usepackage{graphicx}%
\usepackage{amsmath,amssymb,amsfonts,bm}%
\usepackage{booktabs,tabularx,array,multirow}%
\usepackage{pifont}%
\usepackage{xcolor}%
\usepackage{colortbl}%
\definecolor{rowgray}{RGB}{238,238,238}%
\usepackage[ruled,vlined]{algorithm2e}%
\setcitestyle{yysep={,~}}
\newcolumntype{C}{>{\centering\arraybackslash}X}
\theoremstyle{thmstyleone}%
\newtheorem{theorem}{Theorem}%
\newtheorem{lemma}{Lemma}%

\newcommand{\Z}{\mathbb{Z}}
\newcommand{\R}{\mathbb{R}}
\newcommand{\Pf}{P_{\mathrm{F}}}
\newcommand{\Ps}{P_{\mathrm{S}}}
\newcommand{\Pfb}{\bar{P}_{\mathrm{F}}}
\newcommand{\PsIB}{P_{\mathrm{S,IB}}}
\newcommand{\nrm}[1]{\lVert #1\rVert_{W}}
\newcommand{\ub}{\bar{U}}

\begin{document}

\title[Provable difference-test thresholds]{Provable difference-test thresholds for high-integrity GNSS ambiguity resolution}

\author[1]{\fnm{Fei} \sur{Yin}}\email{whu\_yf@whu.edu.cn}
\author*[1]{\fnm{Liang} \sur{Chen}}\email{l.chen@whu.edu.cn}
\author[2]{\fnm{Jingbin} \sur{Liu}}\email{liujingbin@sdust.edu.cn}
\author[2]{\fnm{Xiaodong} \sur{Gong}}\email{gongxiaodong@sdust.edu.cn}
\author[3]{\fnm{Ruizhi} \sur{Chen}}\email{chenruizhi@cuhk.edu.cn}
\affil*[1]{\orgdiv{State Key Laboratory of Information Engineering in Surveying, Mapping and Remote Sensing}, \orgname{Wuhan University}, \orgaddress{\city{Wuhan}, \postcode{430079}, \state{Hubei Province}, \country{China}}}
\affil[2]{\orgdiv{College of Geodesy and Geomatics}, \orgname{Shandong University of Science and Technology}, \orgaddress{\city{Qingdao}, \postcode{266590}, \state{Shandong Province}, \country{China}}}
\affil[3]{\orgdiv{School of Data Science}, \orgname{The Chinese University of Hong Kong, Shenzhen}, \orgaddress{\city{Shenzhen}, \postcode{518172}, \state{Guangdong Province}, \country{China}}}

\abstract{\unboldmath Fixing the integer carrier-phase ambiguities gives centimeter-level positions, but a wrong fix biases them without warning. Safety-critical users therefore need an acceptance test whose failure rate provably stays below a budget, typically $10^{-7}$ to $10^{-9}$. The failure rate of the difference test (DT) and ratio test (RT) cannot be proven to stay below the budget. Conversely, existing provable tests build on integer bootstrapping and lose part of the success rate. Moreover, these guarantees assume a correct covariance, and overbounding it is known to protect only the computed success rate. To address these problems, we propose a method to compute provable DT and RT thresholds, making these tests provable for the first time. Each failure rate is bounded by a sum of closed-form probabilities, one per nonzero lattice vector. However, only terms within a radius are summed exactly, and the infinite remainder is bounded by a product of one-dimensional theta functions. Inverting this bound gives the threshold of each epoch. We also prove that the DT threshold keeps its guarantee under covariance overbounding. In 108 simulated GPS, Galileo and BeiDou geometries, the DT bound was nearly tight down to $10^{-9}$ in three of four strong models. At $10^{-9}$, the provable DT exceeded the success rate of the best bootstrap-based test by 3--25 percentage points on average. On 69,110 epochs of four real baselines, including dual-frequency and dual-system models, the ranking was the same. Overall, if the noise model is overbounded, the DT can guarantee the budget with a high success rate.}


\maketitle

\section{Introduction}\label{sec:intro}

Carrier-phase positioning with global navigation satellite systems (GNSS) reaches centimeter-level accuracy only after the integer ambiguities of the carrier phases have been resolved~\citep{teunissen1995lambda}. Safety-critical users, such as aircraft guided by carrier-phase differential GNSS~\citep{khanafseh2010} and automated vehicles~\citep{reid2019localization}, increasingly require this accuracy. For them, fixing an ambiguity to a wrong integer is the dominant integrity threat. The position is then wrong by a decimeter or more, while the fixed solution looks as precise as a correct one. Integrity architectures therefore allocate a small budget to the probability of a wrong fix, typically $10^{-7}$ to $10^{-9}$. They require that this budget be met with certainty~\citep{khanafseh2010,green2019giab,min2025ssraim}.

The integer least-squares (ILS) estimator, computed with the least-squares ambiguity decorrelation adjustment (LAMBDA) method, maximizes the probability of a correct integer~\citep{teunissen1995lambda,teunissen1999optimality}. A validation test then decides whether to accept it. In the integer aperture (IA) framework, the integer is accepted only if the float solution falls into an aperture region around it~\citep{teunissen2003ia}. The failure rate $\Pf$ is the probability of accepting a wrong integer, and the success rate $\Ps$ is that of accepting the correct one. A test for integrity must provably satisfy $\Pf\le\Pfb$ for the allocated target $\Pfb$ and the covariance of the epoch at hand. Among such tests, the one with the highest $\Ps$, that is, the highest availability, is preferred. Each existing test meets only one of these two conditions.

The prevailing tests build on the ILS solution. The ratio test (RT)~\citep{euler1991} and the difference test (DT)~\citep{tiberius1995} compare the distances of the best and the second-best integer candidates to the float solution. They are among the most powerful IA tests, and the DT performs close to the optimal IA estimator~\citep{verhagen2005thesis}, which maximizes $\Ps$ for a given $\Pf$~\citep{verhagen2006jgcd}. Their thresholds are either fixed values, such as $c=2$ or 3 for the RT, or determined by simulation for a fixed failure rate. The simulated thresholds are stored in look-up tables~\citep{teunissen2009ratio,verhagen2013ratio} or fitted functions~\citep{wang2015threshold}. Other studies approximated the failure rate of the DT~\citep{zhang2015icon,zhang2015dt} or the confidence level of the RT~\citep{feng2012integrity} analytically. \citet{zhao2026ffdt} determined the DT threshold from a union over the Voronoi-relevant lattice vectors, with an approximate inversion validated down to $10^{-5}$. None of these thresholds is guaranteed to meet the target for the epoch at hand~\citep{green2019giab}, for three reasons. The failure rates of the RT and the DT have no closed form~\citep{verhagen2005thesis,verhagen2013ratio}. Look-up tables summarize the covariance of the epoch by a few parameters, and they have exceeded their target in real data~\citep{hou2025ml}. A per-epoch Monte Carlo simulation cannot resolve probabilities of $10^{-9}$. Integrity monitors therefore neglect the wrong fix after validation or assign it a preset probability~\citep{zhang2024ppprtk}.

Tests built on integer bootstrapping (IB), in contrast, have failure rates that can be computed, which is why integrity architectures for carrier-phase differential GNSS adopt them~\citep{khanafseh2010,min2025ssraim}. The success rate of IB follows in closed form from the conditional variances~\citep{teunissen1998success}. A model-driven strategy therefore fixes the ambiguities only if the IB failure rate $1-\PsIB$ is below the target. Integer aperture bootstrapping (IAB) accepts the bootstrapped integer if all conditional residuals lie within a common aperture. Its failure rate is a closed-form lattice sum~\citep{teunissen2005iab}. Its generalization (GIAB) assigns each component its own aperture and failure budget. \citet{green2019giab} verified its failure rate down to $10^{-8}$ with $4\times10^8$ Monte Carlo samples. The price is availability, because the bootstrap-based tests inherit the lower success rate of IB compared with ILS~\citep{teunissen1999optimality}. This loss grows as the target tightens.

A provable test on the ILS solution therefore needs a rigorous bound on its failure rate, and such lattice bounds exist in related settings. The failure rate of the ellipsoidal IA estimator is a sum of $\chi^2$ probabilities over the lattice vectors, which is exact when the ellipsoids do not overlap~\citep{verhagen2005thesis}. \citet{wu2022posterior} computed the posterior probability of the integer over the infinite lattice with a controllable truncation error. Their truncation uses an isotropic lower bound of the metric and a partition of the lattice by a cube. In coding theory, an acceptance test on the whitened float solution is lattice decoding with erasures~\citep{forney1968}, in which a rejected solution is an erasure. Its undetected-error probability has union bounds with terms of the same Gaussian-tail form as our DT bound~\citep{hof2010}. \citet{poltyrev1994} truncated such a union over an infinite constellation by a noise sphere. These coding bounds, however, treat finite codes or ensembles of constellations with a given threshold. The cube truncation suits posterior weights, which decay as $e^{-r^2/2}$ in the lattice distance $r$. The failure-rate terms decay much more slowly, as $e^{-r^2/8}$, and would need many more lattice points. The union bound of \citet{zhao2026ffdt} is evaluated approximately. Its restriction to the Voronoi-relevant vectors has not been shown to cover the failure event of the DT for a positive threshold. None of these results rigorously bounds the DT or RT failure rate for a given correlated lattice in a form computable within one epoch and invertible for the threshold.

Moreover, every provable failure rate, including those of the bootstrap-based tests, assumes a Gaussian float solution with a known covariance. Real carrier-phase errors, however, have heavier tails than the calibrated model~\citep{hou2025gmm}, and the failure rate is very sensitive to the stochastic model~\citep{wang2017reliability}. Integrity practice therefore overbounds the error distributions~\citep{decleene2000}, but such an overbound carries over directly only to linear functions of the errors. A chi-square monitor needs both an upper and a lower bound on the covariance~\citep{rife2013covariance}, whereas solution-separation monitors reduce their integrity event to tail events of linear functions~\citep{joerger2014ss}. For ambiguity resolution, Anderson's theorem shows that an overly pessimistic covariance can only lower the computed success rate of ILS~\citep{teunissen2000precision,teunissen2024primal} and of bootstrapping~\citep{min2025ssraim}. The theorem applies because their correct pull-in regions are symmetric and convex, which the pull-in regions of the wrong integers are not. Anderson's theorem thus bounds only the total probability of a wrong fix, which is one minus the success rate. The probability of each wrong integer, which determines the resulting position error, is not bounded by it. \citet{min2025ssraim} therefore had to assume that every wrong fix violates integrity. \citet{langel2016} found the exact tail probability of the bootstrapped baseline to be non-monotone in the covariance.

Three problems therefore remain. First, no acceptance test on the ILS solution has a failure rate that provably stays below the target for the covariance of the epoch at hand (Table~\ref{tab:coverage}). Second, a bound for such a test involves a sum over the infinite integer lattice, which must be truncated rigorously and still be computed within one epoch. Third, it is open whether a failure-rate guarantee survives covariance overbounding, and at what cost in availability.

\begin{table}[t]
\caption{Properties of ambiguity acceptance tests. ``Provable'': $\Pf\le\Pfb$ holds as a theorem under the Gaussian model. ``Epoch-specific'': the threshold is computed from the covariance of the epoch. Ours: the provable DT and RT of this article\label{tab:coverage}}
\small
\setlength{\aboverulesep}{0pt}\setlength{\belowrulesep}{0pt}\renewcommand{\arraystretch}{1.35}
\renewcommand{\tabularxcolumn}[1]{m{#1}}\setlength{\tabcolsep}{4pt}
\begin{tabularx}{\textwidth}{>{\centering\arraybackslash}m{5.6cm}CCC}
\toprule
Test & Uses the ILS solution & Provable $\Pf\le\Pfb$ & Epoch-specific threshold\\
\midrule
\rowcolor{rowgray}RT/DT with fixed threshold\newline{\footnotesize \citep{euler1991,tiberius1995}} & \ding{51} & \ding{55} & \ding{55}\\
Fixed failure-rate RT/DT, tables or fits\newline{\footnotesize \citep{teunissen2009ratio,wang2015threshold}} & \ding{51} & \ding{55} & \ding{55}\\
\rowcolor{rowgray}Approximate analytical DT\newline{\footnotesize \citep{zhang2015icon,zhao2026ffdt}} & \ding{51} & \ding{55} & \ding{51}\\
Model-driven IB fixing\newline{\footnotesize \citep{teunissen1998success}} & \ding{55} & \ding{51} & \ding{51}\\
\rowcolor{rowgray}IAB and GIAB\newline{\footnotesize \citep{teunissen2005iab,green2019giab}} & \ding{55} & \ding{51} & \ding{51}\\
Ours\rule[-0.9em]{0pt}{2.5em} & \ding{51} & \ding{51} & \ding{51}\\
\bottomrule
\end{tabularx}
\end{table}

To address these problems, we bound the failure rate of the DT and the RT by a union over all nonzero lattice vectors. We truncate this union rigorously and invert the bound for the threshold of every epoch. The main contributions are as follows:
\begin{enumerate}
\item \emph{Provable DT and RT thresholds.} Each nonzero lattice vector contributes the closed-form probability of one half-space (DT) or ball (RT) to the bound, and the threshold of each epoch follows by inverting it. The threshold is computed from the covariance of the epoch at hand and satisfies $\Pf\le\Pfb$ as a theorem under the Gaussian model. It replaces the simulations and look-up tables of the fixed failure-rate approach~\citep{teunissen2009ratio}. It thus brings a provable failure rate to the ILS solution, which the bootstrap-based tests, the only provable tests so far, do not use.
\item \emph{A rigorous truncation computable within one epoch.} We sum the lattice vectors within a radius exactly and bound the infinite remainder by a product of one-dimensional theta functions of the conditional variances that LAMBDA provides. The number of lattice points needed hardly grows with the dimension. The threshold of an epoch with 35 ambiguities thus takes about 0.14~s on one core, which allows single-epoch processing at 1~Hz.
\item \emph{A guarantee under covariance overbounding.} We prove that the DT threshold computed from a covariance that overbounds the true one in the Loewner order still meets the target. We also derive how an underestimated noise raises the failure rate. If the noise standard deviation is underestimated by a factor $\kappa$, a target $\Pfb$ becomes about $\Pfb^{1/\kappa^2}$. A user therefore needs only an upper bound on the covariance, and this law tells how large the bound must be and what it costs in availability.
\item \emph{Evaluation on simulated and real data.} We compare the provable DT with IAB, GIAB and model-driven IB fixing at the same provable target. The comparison uses 108 simulated geometries of the Global Positioning System (GPS), Galileo and BeiDou, and 69,110 epochs of four real short baselines. Importance sampling estimates the true failure rates down to $10^{-9}$. In the strong models, the success rate of the provable DT is the highest at every target, or within 0.05 percentage points of the highest. At $10^{-9}$, it exceeds the best of the other tests by 3--25 percentage points on average in simulation and by up to 13 on real data. Its bound is nearly tight in three of the four strong models, and none of its failure counts on real data exceeds the limit significantly at the 1\% level.
\end{enumerate}
Section~\ref{sec:method} derives the bounds and their properties. Sections~\ref{sec:setup} and~\ref{sec:realexp} report the simulation and the real-data experiments. Section~\ref{sec:discussion} discusses the sources of the gain and the limitations, and Sect.~\ref{sec:conclusions} concludes the article.

\section{Provable thresholds}\label{sec:method}

\begin{figure}[t]
\includegraphics[width=\textwidth]{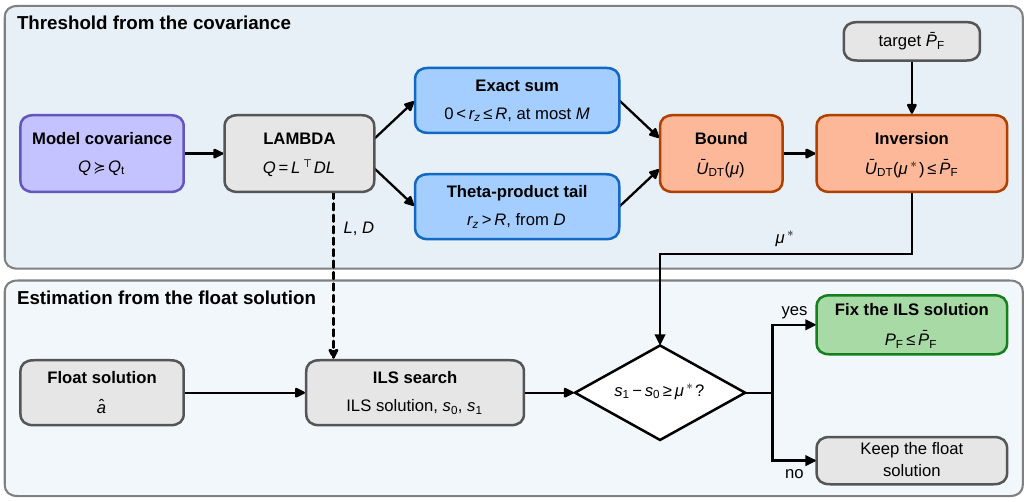}
\caption{Computation of the provable DT for one epoch. Orange, blue and purple boxes: steps of contributions 1, 2 and 3 (Sects.~\ref{sec:union}--\ref{sec:overbound}); gray boxes: inputs and standard steps; dashed arrow: LAMBDA factors used by the ILS search; large frames: the threshold and estimation modules\label{fig:flow}}
\end{figure}

Section~\ref{sec:problem} states the problem. Sections~\ref{sec:union}--\ref{sec:inversion} solve the first two problems of Sect.~\ref{sec:intro}. Section~\ref{sec:union} bounds the failure rate by a union over the lattice vectors, and Sect.~\ref{sec:tail} truncates this infinite union rigorously and cheaply. Section~\ref{sec:inversion} inverts the bound for the threshold of each epoch. Section~\ref{sec:overbound} solves the third problem and shows that the DT guarantee survives covariance overbounding. Figure~\ref{fig:flow} shows how these steps fit together in one epoch. The threshold depends only on the model covariance and the target, and the float solution enters only through the ILS search. The provable RT follows the same steps with its own bound.

\subsection{Problem statement}\label{sec:problem}

Let $\hat a\in\R^n$ be the float ambiguity vector, distributed as $\mathcal N(a,Q)$ with the true integer vector $a\in\Z^n$ and the covariance $Q$. The distances and therefore both tests are invariant under the unimodular transformation of LAMBDA~\citep{teunissen1995lambda}, so we assume without loss of generality that $\hat a$ and $Q$ refer to the decorrelated ambiguities. Let $W=Q^{-1}$ and $\nrm{v}^2=v^\top Wv$, and let $x=\hat a-a\sim\mathcal N(0,Q)$ be the float error. The ILS solution $\check a=\arg\min_{z\in\Z^n}\nrm{\hat a-z}^2$ has the squared distance $s_0=\nrm{\hat a-\check a}^2$, and the second-best integer has $s_1=\min_{z\ne\check a}\nrm{\hat a-z}^2$. The DT accepts $\check a$ if $s_1-s_0\ge\mu$ with $\mu\ge0$, and the RT accepts it if $s_1\ge c\,s_0$ with $c>1$. The failure and success rates are
\begin{equation}
\Pf=\Pr(\check a\ne a,\ \text{accept}),\qquad \Ps=\Pr(\check a=a,\ \text{accept}).
\end{equation}
Both decrease as the threshold increases. Given a target $\Pfb$, we seek for each epoch the smallest threshold that provably satisfies $\Pf\le\Pfb$. We call such a threshold \emph{provable}, short for a threshold with a provable failure rate.

\begin{figure}[t]
\includegraphics[width=\textwidth]{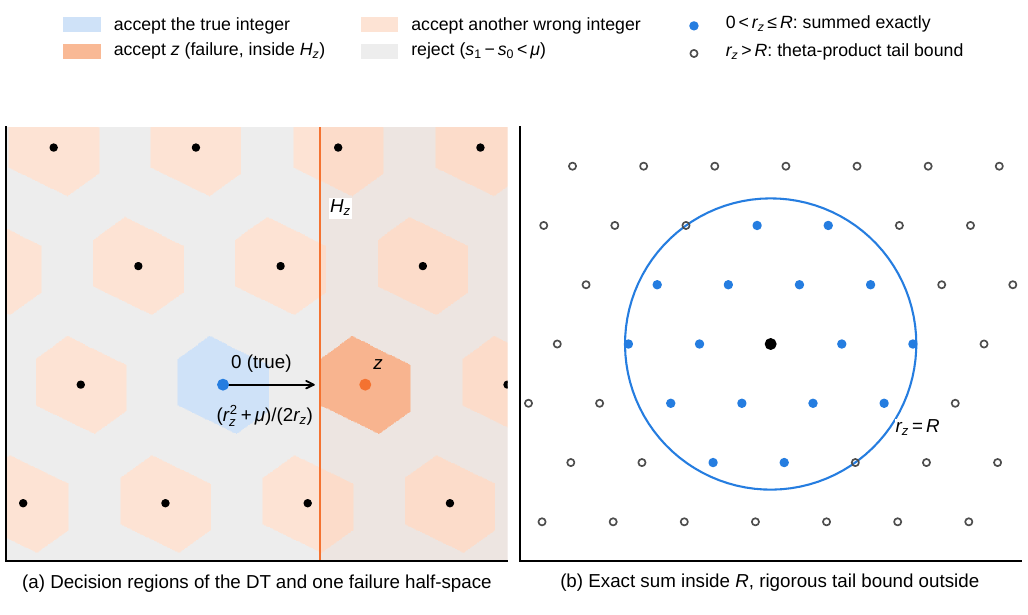}
\caption{The provable DT in whitened coordinates for a two-dimensional lattice, where $\nrm{\cdot}$ becomes the Euclidean norm. (\textbf{a}) Decision regions and the failure half-space $H_z$ of the lattice point $z$, at distance $(r_z^2+\mu)/(2r_z)$ from the origin. (\textbf{b}) Lattice points whose terms of the union bound are summed exactly ($r_z\le R$) or bounded by the theta-product tail ($r_z>R$, Lemma~\ref{lem:tail})\label{fig:schematic}}
\end{figure}

The difficulty is that $\Pf$ is the Gaussian probability of a region bounded by infinitely many hyperplanes (DT) or spheres (RT), one for each pair of lattice points (Fig.~\ref{fig:schematic}a). Neither this region nor its probability has a closed form, which is why the thresholds have so far been obtained by simulation.

\subsection{Union bounds}\label{sec:union}

A wrong fix means that the ILS solution is $\check a=a+z$ for some $z\in\Z^n\setminus\{0\}$. In this case, the true integer $a$ is one of the candidates other than $\check a$, so $s_1\le\nrm{\hat a-a}^2=\nrm{x}^2$. This simple observation turns the failure event into a union of events that each involve only one lattice vector.

\begin{lemma}[DT union bound]\label{lem:dt}
Let $r_z=\nrm{z}$ and $\Phi$ be the standard normal distribution function. For every $\mu\ge0$,
\begin{equation}\label{eq:dt}
\Pf(\mu)\le U_{\mathrm{DT}}(\mu)=\sum_{z\in\Z^n\setminus\{0\}}\Phi\!\left(-\frac{r_z^2+\mu}{2r_z}\right).
\end{equation}
\end{lemma}
\begin{proof}
If $\check a=a+z$ is accepted, then $s_0=\nrm{x-z}^2$ and $\nrm{x}^2-\nrm{x-z}^2\ge s_1-s_0\ge\mu$, that is, $z^\top Wx\ge(r_z^2+\mu)/2$. The failure event is therefore contained in the union of the half-spaces $H_z=\{x:z^\top Wx\ge(r_z^2+\mu)/2\}$ over $z\ne0$. Since $z^\top Wx\sim\mathcal N(0,r_z^2)$, $\Pr(H_z)=\Phi(-(r_z^2+\mu)/(2r_z))$, and the union bound gives~\eqref{eq:dt}.
\end{proof}

For $\mu=0$, \eqref{eq:dt} is the union bound on the ILS failure rate. The threshold $\mu$ moves each half-space away from the origin by $\mu/(2r_z)$ (Fig.~\ref{fig:schematic}a), so the bound decreases as $\mu$ increases. This monotonicity is what allows the bound to be inverted for the threshold (Sect.~\ref{sec:inversion}). For the RT, the event of each lattice vector is a ball.

\begin{lemma}[RT union bound]\label{lem:rt}
For every $c>1$,
\begin{equation}\label{eq:rt}
\Pf(c)\le U_{\mathrm{RT}}(c)=\sum_{z\in\Z^n\setminus\{0\}}\Pr\!\left(\chi'^2_n\!\left(\frac{c^2r_z^2}{(c-1)^2}\right)\le\frac{c\,r_z^2}{(c-1)^2}\right),
\end{equation}
where $\chi'^2_n(\lambda)$ is a noncentral $\chi^2$ variable with $n$ degrees of freedom and noncentrality $\lambda$.
\end{lemma}
\begin{proof}
If $\check a=a+z$ is accepted, then $\nrm{x}^2\ge s_1\ge c\,s_0=c\nrm{x-z}^2$. In the whitened coordinates $y=W^{1/2}x\sim\mathcal N(0,I_n)$ and $\zeta=W^{1/2}z$, this inequality describes the ball with center $c\zeta/(c-1)$ and radius $\sqrt c\,r_z/(c-1)$. The probability that $y$ lies in this ball is the noncentral $\chi^2$ probability in~\eqref{eq:rt}.
\end{proof}

Both bounds have one closed-form term per lattice vector and no unknown quantity. They are upper bounds, because every failure event is counted at least once and possibly more than once. Section~\ref{sec:tightness} shows that the overcounting is small at the targets of interest.

\subsection{Rigorous truncation}\label{sec:tail}

The sums in~\eqref{eq:dt} and~\eqref{eq:rt} are infinite, and the second problem of Sect.~\ref{sec:intro} is to truncate them rigorously within the time of one epoch. We split them at a radius $R$, enumerate the lattice vectors with $0<r_z\le R$, sum their terms exactly, and bound the remainder with the conditional variances that LAMBDA already computes. Let $Q=L^\top DL$ be the triangular factorization used by LAMBDA, with $L$ unit lower triangular and $D=\operatorname{diag}(D_1,\dots,D_n)$ the conditional variances~\citep{teunissen1995lambda,chang2005mlambda}. Then
\begin{equation}\label{eq:cond}
r_z^2=\sum_{i=1}^n\frac{(z_i-\gamma_i)^2}{D_i},
\end{equation}
where $\gamma_i$ depends only on $z_{i+1},\dots,z_n$. Let $\theta(s)=\sum_{j\in\Z}e^{-sj^2}$ denote the one-dimensional theta function.

\begin{lemma}[Theta-product tail bound]\label{lem:tail}
For all $R>0$, $a>0$ and $0<t<a$,
\begin{equation}\label{eq:theta}
\sum_{z\in\Z^n:\,r_z>R}e^{-a r_z^2}\le e^{-(a-t)R^2}\prod_{i=1}^n\theta\!\left(\frac{t}{D_i}\right).
\end{equation}
\end{lemma}
The proof is given in Appendix~\ref{app:tail}. Its key step is that a shifted one-dimensional theta sum $\sum_j e^{-s(j-\gamma)^2}$ never exceeds the unshifted one, which follows from Poisson summation. The product therefore depends only on the conditional variances, so the tail bound holds for any correlated lattice and needs only $n$ one-dimensional theta functions. Poisson summation also gives the frequency-domain expressions of \citet{teunissen2026fourier} for the success and failure rates of IAB, which likewise depend only on the conditional variances. Here it serves to bound the tail of a union over the lattice, for tests on the ILS solution.

Lemma~\ref{lem:tail} bounds sums of Gaussian exponentials, so the DT and RT terms are first bounded by such exponentials. With $\Phi(-u)\le\frac12e^{-u^2/2}$ for $u\ge0$ and $(r^2+\mu)^2/(4r^2)\ge r^2/4+\mu/2$, the DT term satisfies $\Phi(-(r^2+\mu)/(2r))\le\frac12e^{-\mu/4}e^{-r^2/8}$. The RT ball lies in the half-space at distance $r\sqrt c/(\sqrt c+1)$ from the origin, so the RT term is at most $\frac12e^{-a_cr^2}$ with $a_c=c/(2(\sqrt c+1)^2)$. Lemma~\ref{lem:tail} then bounds the tails by
\begin{align}
T_{\mathrm{DT}}(\mu;R)&=\tfrac12e^{-\mu/4}\inf_{0<t<1/8}e^{-(1/8-t)R^2}\prod_{i=1}^n\theta(t/D_i),\label{eq:tdt}\\
T_{\mathrm{RT}}(c;R)&=\tfrac12\inf_{0<t<a_c}e^{-(a_c-t)R^2}\prod_{i=1}^n\theta(t/D_i).\label{eq:trt}
\end{align}
The free parameter $t$ trades the exponential factor, which grows with $t$, against the theta product, which shrinks with $t$. Its minimization is one-dimensional and smooth, and every $t$ in the interval gives a valid bound. For small arguments, where the series converges slowly, $\theta(s)$ is evaluated through Jacobi's imaginary transformation $\theta(s)=\sqrt{\pi/s}\,\theta(\pi^2/s)$~\citep{olver2010nist}.

The vectors with $r_z\le R$ are enumerated completely by Schnorr--Euchner search over the decorrelated ambiguities~\citep{schnorr1994,agrell2002}. We choose $R$ such that $T_{\mathrm{DT}}(0;R)\le10^{-16}$ and reduce it if more than $M$ points would have to be enumerated. The bound stays rigorous for any $R$, because a smaller $R$ only moves terms from the exact sum to the tail. To evaluate the exact part quickly, the 4000 shortest vectors are summed individually. The others are grouped into bins of relative width $2\times10^{-3}$ in $r_z$, and each vector is counted with the largest term in its bin. For the DT, this largest term occurs at $r=\sqrt\mu$ clipped to the bin, because $(r^2+\mu)/(2r)$ is smallest there. For the RT, the ball of each vector in a bin with $r_{\mathrm{lo}}\le r_z\le r_{\mathrm{hi}}$ is replaced by a larger ball in the same direction that contains it. This ball has its center at the distance $c(r_{\mathrm{lo}}+r_{\mathrm{hi}})/(2(c-1))$ from the origin and the radius $[\sqrt c\,r_{\mathrm{hi}}+c(r_{\mathrm{hi}}-r_{\mathrm{lo}})/2]/(c-1)$. The binning can only increase the bound.

The bounds that are actually computed are therefore
\begin{equation}\label{eq:computed}
\ub_{\mathrm{DT}}(\mu)=\sum_{0<r_z\le R}\Phi\!\left(-\frac{r_z^2+\mu}{2r_z}\right)+T_{\mathrm{DT}}(\mu;R),
\end{equation}
and $\ub_{\mathrm{RT}}(c)$ analogously, with the binned sums in place of the exact ones.

\subsection{Threshold inversion}\label{sec:inversion}

The provable DT threshold is the smallest $\mu$ whose computed bound meets the target,
\begin{equation}\label{eq:mustar}
\mu^\ast=\min\{\mu\ge0:\ \ub_{\mathrm{DT}}(\mu)\le\Pfb\}.
\end{equation}
The bound $\ub_{\mathrm{DT}}(\mu)$ is continuous and strictly decreasing in $\mu$, because each term and the tail are. If $\ub_{\mathrm{DT}}(0)\le\Pfb$, then $\mu^\ast=0$ and the ILS solution can be accepted without a test. Otherwise $\mu^\ast$ is the unique root of $\ub_{\mathrm{DT}}(\mu)=\Pfb$, which we find by Brent's method on $\log\ub_{\mathrm{DT}}$. If the returned value lies slightly below the root, we increase it until $\ub_{\mathrm{DT}}(\mu^\ast)\le\Pfb$ holds, so that the root-finding tolerance cannot violate the target. The RT threshold $c^\ast$ is found by bisection. As $c$ increases, the balls of Lemma~\ref{lem:rt} shrink and $a_c$ grows, so every term of $U_{\mathrm{RT}}$ and the tail decrease. The bisection therefore returns a value with $\ub_{\mathrm{RT}}(c^\ast)\le\Pfb$. If it finds no such value below $c=10^6$, the RT accepts no solution in that epoch. Algorithm~\ref{alg:cert} summarizes the procedure for the DT.

\begin{algorithm}[t]
\caption{Provable DT threshold for one epoch}\label{alg:cert}
\LinesNumbered
\KwIn{float covariance $Q_{\hat a}$, target $\Pfb$, point budget $M$}
\KwOut{threshold $\mu^\ast$ with $\Pf(\mu^\ast)\le\Pfb$}
Decorrelate with LAMBDA: $Q=L^\top DL$\;
Choose $R$ with $T_{\mathrm{DT}}(0;R)\le10^{-16}$\;
Reduce $R$ until at most $M$ vectors satisfy $r_z\le R$\;
Enumerate all $z$ with $0<r_z\le R$ and store their norms (exact or binned)\;
\eIf{$\ub_{\mathrm{DT}}(0)\le\Pfb$}{$\mu^\ast\leftarrow0$\;}{Solve $\ub_{\mathrm{DT}}(\mu)=\Pfb$ for $\mu$\;
Increase $\mu$ slightly until $\ub_{\mathrm{DT}}(\mu)\le\Pfb$\;
$\mu^\ast\leftarrow\mu$\;}
Accept the ILS solution if $s_1-s_0\ge\mu^\ast$\;
\end{algorithm}

\begin{theorem}\label{thm:cert}
If $\hat a\sim\mathcal N(a,Q)$, the DT with threshold $\mu^\ast$ and the RT with threshold $c^\ast$ both have a failure rate $\Pf\le\Pfb$.
\end{theorem}
\begin{proof}
By Lemmas~\ref{lem:dt}--\ref{lem:tail}, $\Pf(\mu^\ast)\le U_{\mathrm{DT}}(\mu^\ast)\le\ub_{\mathrm{DT}}(\mu^\ast)\le\Pfb$, and likewise for the RT.
\end{proof}

Theorem~\ref{thm:cert} solves the first problem of Sect.~\ref{sec:intro}. The thresholds are computed from the covariance of the epoch at hand, and they meet the target under the Gaussian model without any simulation.

\subsection{Covariance overbounding}\label{sec:overbound}

Theorem~\ref{thm:cert} assumes that $Q$ is the true covariance. In practice, $Q$ is a model, and integrity requires that the guarantee hold for every true covariance the model overbounds. We show this for the DT only, because the argument needs the half-spaces of Lemma~\ref{lem:dt}.

\begin{theorem}[DT under overbounding]\label{thm:overbound}
Let the threshold $\mu^\ast$ and the weight matrix $W=Q^{-1}$ be computed from the model covariance $Q$. Let the true float error be $x\sim\mathcal N(0,Q_{\mathrm t})$ with a positive definite $Q_{\mathrm t}\preceq Q$. Then the true failure rate of the DT satisfies $\Pf\le\ub_{\mathrm{DT}}(\mu^\ast)\le\Pfb$, and its true success rate is at least the success rate computed under $\mathcal N(0,Q)$.
\end{theorem}
Theorem~\ref{thm:overbound} means that the DT guarantee needs only an upper bound on the covariance. The proof (Appendix~\ref{app:overbound}) uses three facts. The inclusion of the failure event in the union of the $H_z$ holds for any distribution. Under the true distribution, $\operatorname{Var}(z^\top Wx)=z^\top WQ_{\mathrm t}Wz\le r_z^2$, and since $\mu\ge0$, every threshold $(r_z^2+\mu)/2$ is nonnegative, so a smaller variance can only reduce each term. The correct acceptance region of the DT is an intersection of slabs~\citep{verhagen2006jgcd}, which is symmetric and convex. Anderson's theorem~\citep{anderson1955}, which \citet{teunissen2000precision} and \citet{teunissen2024primal} applied to the ILS pull-in region, therefore gives the bound on the success rate. A user who plans with the model covariance thus never overestimates the success rate of the DT.

Two remarks limit the scope of the theorem. First, it concerns the bound and not the exact failure rate. For $\mu=0$, the DT accepts every ILS solution, so $\Pf=1-\Ps$ and the exact failure rate cannot exceed its model value~\citep{teunissen2000precision}. For $\mu>0$, the rejection region breaks this ordering, and we found counterexamples in weak two-dimensional models. The guarantee of the theorem is not affected, because it rests on the bound. Second, it requires a zero-mean error and a float solution that is a fixed linear function of the observations. Biases cannot be absorbed by inflating the covariance~\citep{langel2016}.

If the noise is underestimated, the guarantee is lost, and its loss can be quantified. Let the true covariance be $\kappa_{\mathrm t}^2Q_0$ while the threshold is designed for $\kappa_{\mathrm d}^2Q_0$. Each term of~\eqref{eq:dt} then becomes $\Phi(-(r_z^2+\mu)/(2r_z)\cdot\kappa_{\mathrm d}/\kappa_{\mathrm t})$. Since the bound is dominated by the shortest lattice vectors, where $\log\Phi(-u)\approx-u^2/2$, the true failure rate is approximately
\begin{equation}\label{eq:kappa}
\Pf\approx\Pfb^{\,\kappa_{\mathrm d}^2/\kappa_{\mathrm t}^2}.
\end{equation}
This is an elementary consequence of the Gaussian tails. The DT statistic scales inversely with a variance factor~\citep{wang2017reliability}. The sensitivity of linear integrity monitors to the ratio of modeled to true sigma is also well known~\citep{pervan2001sigma}. The smaller the target, the larger the factor by which a given underestimation inflates the failure rate. Conversely, overbounding by a factor $\kappa_{\mathrm d}$ costs the same availability as tightening the target from $\Pfb$ to $\Pfb^{\,\kappa_{\mathrm d}^2}$.

\section{Simulation experiments}\label{sec:setup}

The simulation experiments test contributions 1--3 on geometries for which the true failure rate can be estimated down to $10^{-9}$. Sections~\ref{sec:success} and~\ref{sec:tightness} test the provable thresholds (contribution~1), Sect.~\ref{sec:time} tests the truncation (contribution~2), and Sect.~\ref{sec:mismatch} tests the guarantee under covariance overbounding (contribution~3).

\subsection{Simulated geometries}\label{sec:geom}

We used the broadcast ephemerides of GPS, Galileo and BeiDou of 16 December 2020~\citep{montenbruck2017mgex} and three sites (Wuhan, Perth and Delft), each at six epochs four hours apart. This gives 18 geometries per model with a cutoff elevation of $10^\circ$. Each model is a single-epoch, short-baseline double-difference model with the baseline and the ambiguities as unknowns. The zenith standard deviation of the undifferenced phase is 3~mm, and that of the code is 0.15 or 0.30~m. Both are weighted by $1/\sin^2$ of the elevation, and atmospheric delays are neglected. Table~\ref{tab:models} lists the six models, which range from weak (single-frequency GPS) to strong (three systems). We implemented LAMBDA following the conventions of the modified LAMBDA method~\citep{chang2005mlambda}; it agreed with RTKLIB~\citep{takasu2009rtklib} on all 2400 test cases.

\begin{table}[t]
\caption{Simulated models (18 geometries each). $n$: number of ambiguities; $\PsIB$: IB success rate (median over the geometries, minimum in parentheses)\label{tab:models}}
\footnotesize
\begin{tabular}{@{}ccccc@{}}
\toprule
\textbf{Model} & \textbf{Systems and signals} & \textbf{Code $\sigma$} & \textbf{$n$ (median)} & \textbf{$\PsIB$}\\
\midrule
G1-p30 & GPS L1 & 0.30 m & 8 & 0.44 (0.095)\\
G1-p15 & GPS L1 & 0.15 m & 8 & 0.76 (0.34)\\
GE1-p30 & GPS L1, Galileo E1 & 0.30 m & 15 & 0.9955 (0.953)\\
GE1-p15 & GPS L1, Galileo E1 & 0.15 m & 15 & 0.99959 (0.991)\\
G2-p30 & GPS L1, L2 & 0.30 m & 16 & 0.99972 (0.995)\\
GEC1-p30 & GPS L1, Galileo E1, BeiDou B1I & 0.30 m & 35 & 0.99992 (0.9996)\\
\bottomrule
\end{tabular}
\end{table}

\subsection{Compared tests}\label{sec:tests}

All tests were set to the same provable target $\Pfb\in\{10^{-3},\dots,10^{-9}\}$. Besides the provable DT and RT, we evaluated three bootstrap-based tests whose failure rate is provable as well. The first is IAB with the largest aperture whose exact failure rate is at most $\Pfb$, computed by a tree sum with a rigorous bound on the pruned mass~\citep{teunissen2005iab}. The second is GIAB with the risk allocation of \citet[Algorithm~3]{green2019giab}. The third is model-driven IB fixing, which fixes all ambiguities if $1-\PsIB\le\Pfb$. GIAB was designed for partial ambiguity resolution, but its partial fixes were not credited. As for the other tests, only the correct fixing of all ambiguities was counted as a success.

As references that are not provable, we also evaluated the fixed failure-rate approach in two forms. First, the DT and RT thresholds were calibrated for each geometry on importance samples (Sect.~\ref{sec:is}) such that the estimated failure rate equals the target. This is the threshold that a simulation for exactly this geometry would return and that look-up tables and fitted functions approximate. Second, we applied the threshold function of \citet{wang2015threshold} for the DT, which is indexed by the IB success rate and available for targets of $10^{-2}$ and $10^{-3}$. The success rates of the bootstrap-based tests were computed in closed form, and those of the DT and the RT by $10^6$ Monte Carlo samples per geometry. The provable thresholds used a point budget of $M=3\times10^6$; Sect.~\ref{sec:time} shows that $M=10^4$ gives almost the same results.

\subsection{Importance sampling}\label{sec:is}

Monte Carlo sampling cannot verify failure rates of $10^{-9}$. We therefore estimated the true failure rates with the ALOE (at least one rare event) importance sampler for unions of rare events~\citep{owen2019aloe}, which \citet{elvira2019} applied to symbol error rates. Its events are the half-spaces of Lemma~\ref{lem:dt} for the 4000 shortest lattice vectors; for the RT, they are the half-spaces that contain its balls. Each sample picks a half-space with probability proportional to its probability and is then drawn exactly from the Gaussian conditioned on it. Let $P_\Sigma$ be the sum of the half-space probabilities and $S(x)$ the number of half-spaces that contain $x$. Then $P_\Sigma\mathbf 1_F(x)/S(x)$ is an unbiased estimate of the probability of any event $F$ inside their union, here the part of the failure event that these half-spaces cover. Because each summand lies between 0 and $P_\Sigma$, the squared relative standard error is at most $(P_\Sigma/\Pf-1)/N$ for $N$ samples. The sample standard error therefore remains reliable at $10^{-9}$.

For the DT, the half-spaces were placed at the threshold whose bound equals $4\Pfb$, so that one set of $10^5$ samples serves every threshold above it. Where a calibrated DT threshold (Sect.~\ref{sec:tests}) fell below it, these samples did not cover it and were redrawn with $40\Pfb$ or $400\Pfb$ in place of $4\Pfb$. For the RT, the number of samples was chosen for a relative standard error of about 2\%, with at most $2\times10^6$. The calibrated RT thresholds used a second set of samples, placed like that of the DT. The median relative standard error was 0.6\% for the DT and 2\% for the RT at $10^{-9}$. The rest of the failure event lies in the half-spaces of the lattice vectors beyond the 4000 shortest. Their probabilities sum to at most $10^{-4}$ of the target in a typical geometry of the strong models. In the worst geometry, they sum to 7\% of the target, and the estimate itself is far below the target there. Quadrupling the number of vectors for one geometry of \mbox{GE1-p30} changed no estimate significantly. Where plain Monte Carlo with $10^6$ samples saw at least 50 failures (235 combinations of geometry, test and target), the two estimates agreed. Their ratio had a mean of 1.00--1.02, and their standardized difference had a standard deviation of 0.99--1.16 with no value beyond 3.

\subsection{Success rate at the same provable target}\label{sec:success}

\begin{figure}[t]
\includegraphics[width=\textwidth]{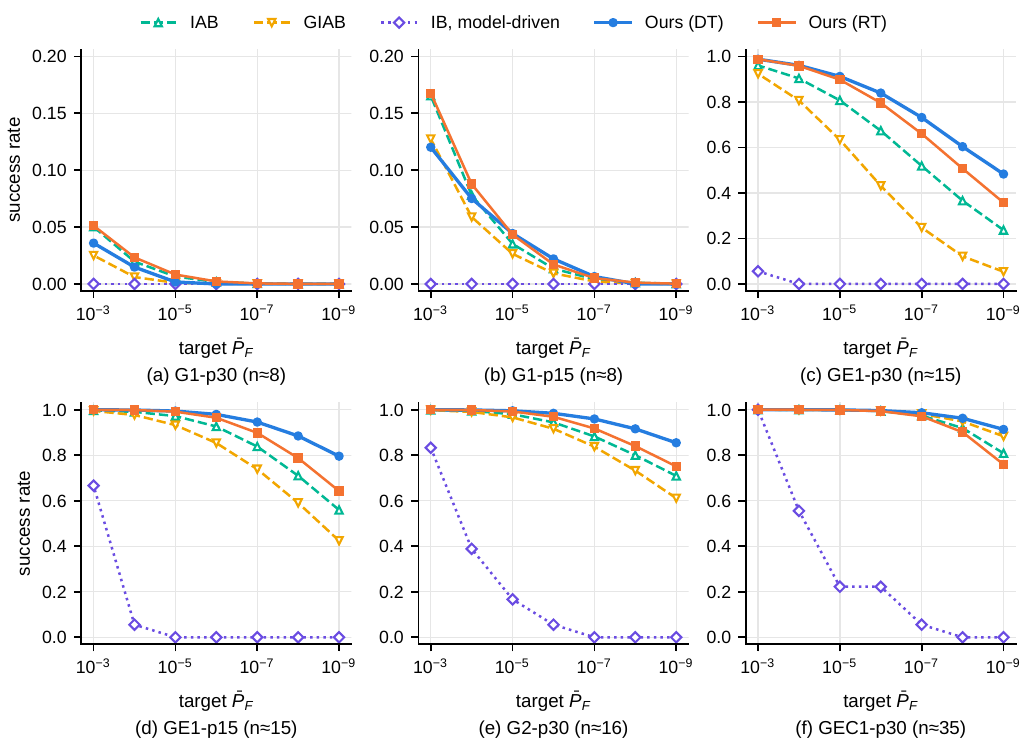}
\caption{Success rate of the provable tests versus the target failure rate for the six simulated models (mean over 18 geometries). Panels (a) and (b) have a smaller vertical scale\label{fig:success}}
\end{figure}

In all four strong models, the provable DT had the highest success rate of all provable tests at every target (Fig.~\ref{fig:success}c--f; Online Resource~1, Table~S1). At $10^{-3}$, it tied with the provable RT in \mbox{GE1-p30} and \mbox{GEC1-p30}. Its lead grew as the target tightened. Relative to the best bootstrap-based test in each geometry, the provable DT gained on average 24.6, 21.8, 12.8 and 3.0 percentage points at $10^{-9}$ for \mbox{GE1-p30}, \mbox{GE1-p15}, \mbox{G2-p30} and \mbox{GEC1-p30}. Model-driven IB fixing was rarely available below $10^{-5}$, because the single-epoch IB failure rate had a median of $3.5\times10^{-4}$ in these models. The provable RT was second best in three models but stayed 10--15 percentage points below the DT at $10^{-9}$. In \mbox{GEC1-p30} ($n\approx35$), GIAB exceeded IAB at $10^{-6}$ and below, because one common aperture wastes budget in many dimensions. The provable DT remained the best.

In the single-frequency GPS models, all provable tests had success rates below 0.2 at $10^{-3}$ and below 0.05 at $10^{-5}$ and below (Fig.~\ref{fig:success}a,b). In \mbox{G1-p30}, IAB and the provable RT were slightly better than the provable DT at every target from $10^{-3}$ to $10^{-6}$. In \mbox{G1-p15}, they were better at $10^{-3}$ and $10^{-4}$, and the provable DT was best at $10^{-5}$ to $10^{-7}$. These models have many short lattice vectors of similar length, which makes the union bound loose. Such models call for partial ambiguity resolution.

\subsection{Tightness of the bound}\label{sec:tightness}

\begin{figure}[t]
\includegraphics[width=\textwidth]{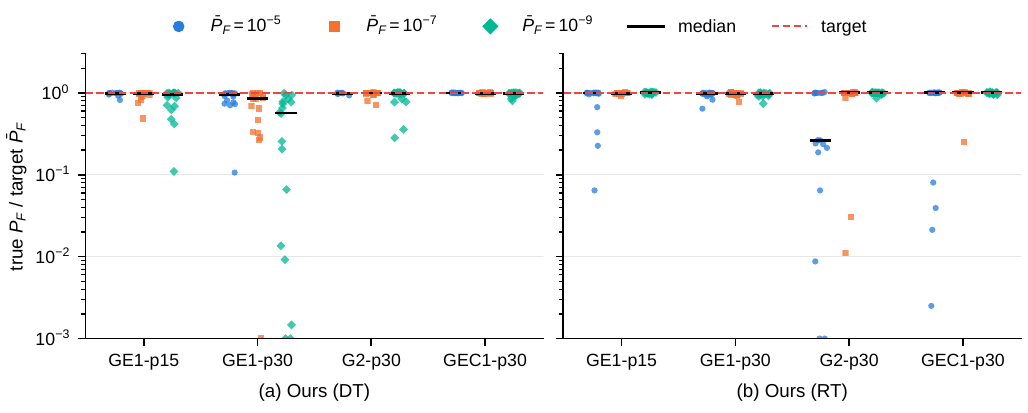}
\caption{True failure rate of Ours (DT) and Ours (RT) relative to the target in each geometry, estimated by importance sampling (markers, one shape per target), with medians (bars). For Ours (DT), only geometries with $\mu^\ast>0$ are shown; ratios below $10^{-3}$ are drawn at the lower edge\label{fig:tightness}}
\end{figure}

Importance sampling showed the DT bound to be nearly tight down to $10^{-9}$ in three of the four strong models (Fig.~\ref{fig:tightness}). For the provable DT in \mbox{GE1-p15}, \mbox{G2-p30} and \mbox{GEC1-p30}, the median ratio of the true failure rate to the target was 0.96--1.00 at $10^{-5}$, $10^{-7}$ and $10^{-9}$. In \mbox{GE1-p30}, the bound loosened as the target tightened (median 0.95, 0.85 and 0.57), because several short vectors of similar length are counted repeatedly. Over all seven targets, 369 combinations of geometry and target had a positive threshold ($\mu^\ast>0$). Only these test the tightness, because with $\mu^\ast=0$ the bound lies below the target already at $\mu=0$. Their largest ratio was 1.013. Two lay more than two standard errors above the target and none more than three, which is consistent with $\Pf\le\Pfb$ among 369 comparisons. The provable RT was also nearly tight at $10^{-9}$ (medians 0.97--1.00). Over all 504 combinations, its largest ratio was 1.04, again with none more than three standard errors above the target.

\begin{figure}[t]
\includegraphics[width=\textwidth]{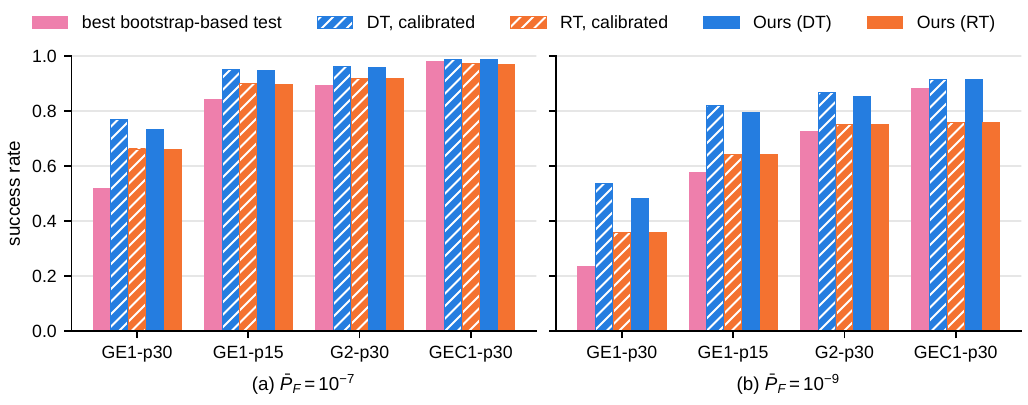}
\caption{Success rate in the strong models (mean over 18 geometries). Calibrated: DT or RT threshold calibrated to the target for each geometry (Sect.~\ref{sec:tests}); best bootstrap-based test: the best of IAB, GIAB and model-driven IB fixing in each geometry\label{fig:calibrated}}
\end{figure}

A nearly tight bound leaves little room for the fixed failure-rate approach (Fig.~\ref{fig:calibrated}). A DT threshold calibrated exactly to the target for each geometry (Sect.~\ref{sec:tests}) raised the mean success rate at $10^{-9}$ by 0.2--5.5 percentage points. This is 8--22\% of the lead of the provable DT over the best bootstrap-based test. The calibrated RT threshold differed from the provable one by 0.1\% in the median, so the calibrated RT stayed 10--16 percentage points below the provable DT at $10^{-9}$. In these models, a fixed failure-rate RT therefore cannot reach the mean success rate of the provable DT at tight targets, however accurate its table is. At $10^{-3}$, the threshold function of \citet{wang2015threshold} set a threshold in 33 of the 108 geometries and met its target in all of them. In the 26 of these geometries that belong to the strong models, its success rate was on average 0.3 percentage points below that of the provable DT. In the seven that belong to the G1 models, where the union bound is loose, it was 13 points above (0.53 against 0.40). Neither the calibrated thresholds nor the threshold function is provable, and the function is not available below $10^{-3}$.

\subsection{Truncation and computation time}\label{sec:time}

The theta-product tail kept the number of lattice points small enough for the threshold to be computed within one epoch (Table~\ref{tab:time}). We compared it with two other rigorous truncations of the same union bound. In the sphere truncation of \citet{poltyrev1994}, the error lies outside a sphere of radius $\rho$ with probability $\Pr(\chi^2_n>\rho^2)$, and inside it only lattice vectors with $\rho-s\le r_z\le\rho+s$, $s=\sqrt{\rho^2-\mu}$, can contribute. The cube truncation transfers the construction of \citet{wu2022posterior}, with an isotropic metric and a partition by a box, to the failure-rate sum, in the version most favorable to it. All three share the same exact part and differ only in how they bound the rest. In the strong models, the theta-product tail needed the fewest points, and its advantage grew with the dimension. With a budget of $10^3$ points, its mean success rate over the targets $10^{-5}$--$10^{-9}$ was 0--6.3 percentage points below that of full enumeration. The sphere and cube truncations fell 3--28 and 19--55 points below it. With $10^4$ points, it lost at most 0.6 percentage points. In the weak G1 models, the sphere truncation needed 2--4 times fewer points, but these models are not usable below $10^{-5}$ anyway. A trivial bound, $\Pf\le\Pr(\chi^2_n\ge\mu)$, is rigorous as well but far too conservative. For \mbox{GE1-p30}, it reached a mean success rate of only 0.090 over the targets $10^{-5}$--$10^{-9}$, against 0.714 for the provable DT.

\begin{table}[t]
\caption{Rigorous truncations of the DT union bound and computation time. Points: lattice points that must be enumerated for the remainder to fall below 1\% of $\Pfb$ (median over the geometries and the targets $10^{-3}$--$10^{-9}$, $\log_{10}$; numbers beyond the enumerated points are extrapolated with the volume of the search ellipsoid). Success: mean over $\Pfb=10^{-5}$--$10^{-9}$ with at most $10^3$ enumerated points. Ours: the theta-product tail and, for the time, the provable DT that uses it. The best value of each group of columns is in bold. Time: median per epoch for decorrelation, enumeration of at most $10^4$ points and inversion for one target, Python with Numba on one core of an AMD Ryzen 7 7700 at a fixed clock of 4.5~GHz\label{tab:time}}
\small
\setlength{\tabcolsep}{5pt}
\begin{tabular}{@{}cccccccccc@{}}
\toprule
 & & \multicolumn{3}{c}{\textbf{Points ($\log_{10}$)}} & \multicolumn{3}{c}{\textbf{Success, $\le10^3$ points}} & \multicolumn{2}{c}{\textbf{Time (ms)}}\\
\cmidrule(lr){3-5}\cmidrule(lr){6-8}\cmidrule(l){9-10}
\textbf{Model} & $n$ & Sphere & Cube & Ours & Sphere & Cube & Ours & IAB & Ours\\
\midrule
GE1-p15 & 15 & 3.3 & 4.2 & \textbf{2.5} & 0.815 & 0.621 & \textbf{0.903} & \textbf{31} & 59\\
GE1-p30 & 15 & 4.1 & 5.2 & \textbf{3.4} & 0.432 & 0.165 & \textbf{0.650} & \textbf{50} & 62\\
G2-p30 & 16 & 3.0 & 4.0 & \textbf{2.0} & 0.880 & 0.750 & \textbf{0.935} & \textbf{44} & 62\\
GEC1-p30 & 35 & 3.0 & 5.6 & \textbf{1.1} & 0.946 & 0.549 & \textbf{0.972} & \textbf{14} & 144\\
\bottomrule
\end{tabular}
\end{table}

With at most $10^4$ points, the provable DT threshold of one epoch took a median of 59--62~ms for $n\approx15$ and 144~ms for $n\approx35$. Of this time, the inversion for one target took 12--27~ms. The total is 1.2--1.9 times the time of the tree sum of IAB for $n\approx15$ and ten times that time for $n\approx35$. It allows single-epoch processing at 1~Hz on one core, although the implementation is not optimized.

\subsection{Covariance overbounding}\label{sec:mismatch}

\begin{figure}[t]
\includegraphics[width=\textwidth]{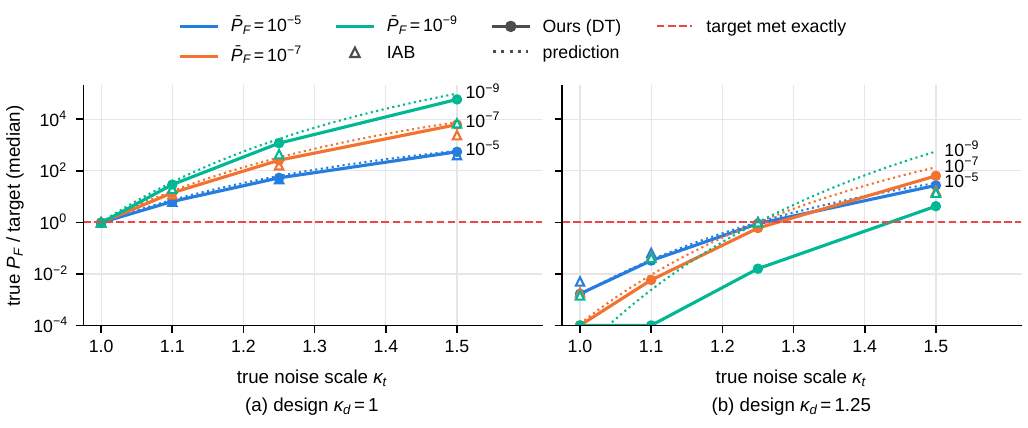}
\caption{True failure rate relative to the target when the design noise scale $\kappa_{\mathrm d}$ differs from the true one $\kappa_{\mathrm t}$ (median over the strong models and geometries). Dotted lines: prediction~\eqref{eq:kappa}, labeled with $\Pfb$; medians below $10^{-4}$ are drawn at the lower edge\label{fig:kappa}}
\end{figure}

When the true noise scale $\kappa_{\mathrm t}$ exceeded the noise scale of the threshold design $\kappa_{\mathrm d}$, the true failure rate rose far above the target, as~\eqref{eq:kappa} predicts (Fig.~\ref{fig:kappa}a). With $\kappa_{\mathrm d}=1$, a true noise 10\% and 25\% above the design value raised the failure rate of the provable DT at $10^{-9}$ to 29 and 1190 times the target (median). Equation~\eqref{eq:kappa} predicts 36 and 1700. IAB, whose failure rate under the true noise we computed exactly, rose somewhat less (to 20 and 440 times the target) but followed the same law. Any test whose failure rate sits at the target is sensitive in this way. A test with a loose bound appears robust only because its true failure rate lies far below the target. When the thresholds were designed for $\kappa_{\mathrm d}=1.25$, every true noise up to $\kappa_{\mathrm t}=1.25$ kept the provable DT within the target, as Theorem~\ref{thm:overbound} requires (Fig.~\ref{fig:kappa}b). The largest estimated ratio of the true failure rate to the target was 0.9998. This margin costs much availability, as the success rate of the provable DT at $10^{-9}$ dropped by 32--58 percentage points. On average, it still stayed above that of IAB in all four models. Below $10^{-7}$, the accuracy of the noise model therefore matters more than the choice of the test.

\section{Real-data experiments}\label{sec:realexp}

The real-data experiments test whether the provable DT keeps its gain and its guarantee on real receivers (contribution~1). They also test how large a noise overbound the guarantee needs in practice (contribution~3).

\subsection{Data and processing}\label{sec:realdata}

We processed four short baselines with five receiver types. GOPE--GOP6 (4.09~m; Trimble Alloy and Septentrio PolaRx5) was taken from the 1-s data of 27 October 2026, decimated to 10~s (8638 epochs). The three Wettzell baselines were taken from the 30-s data of 27 October to 2 November 2026 (60,472 epochs)~\citep{johnston2017igs,bruyninx2019epn}. They are WTZR--WTZZ (1.59~m; Leica GR50 and Javad TRE\_3 DELTA), WTZZ--WTZA (1.51~m) and WTZR--WTZA (3.06~m; WTZA with a Septentrio PolaRx5S and a different antenna type). Every epoch was processed independently with broadcast ephemerides. Between receivers of different types, the time tags differ by up to a millisecond, which we corrected with the median of the single-differenced code observations.

The true baseline of each day is the median of the dual-frequency GPS+Galileo fixed solutions with a ratio of at least 3. For WTZR--WTZZ, whose antennas are of the same type, its length agreed with the coordinates of the EUREF Permanent GNSS Network~\citep{bruyninx2019epn} within 0.6~mm. The true integers follow by rounding. The phase and code noise was calibrated by maximum likelihood for each day, system and frequency. The calibrated phase noise of the signals used was 1.2--1.8~mm on GOPE--GOP6 and WTZR--WTZZ and 1.8--3.8~mm on the two baselines with WTZA. Because a user has to calibrate the noise beforehand, we also evaluated the Wettzell data of 28 October to 2 November with the noise calibrated on 27 October.

We evaluated the single-frequency GPS model (G1, $n\approx8$) and two strong models, GPS L1 and L2 (G2, $n\approx16$) and GPS L1 with Galileo E1 (GE1, $n\approx15$). On the real data, the provable DT, IAB, GIAB and model-driven IB fixing were set to the targets of Sect.~\ref{sec:tests}. A target of $10^{-2}$ was added, at which failures are frequent enough to be counted. The RT was applied with the fixed thresholds $c=2$ and $c=3$ for comparison. With the cutoff elevation of $10^\circ$ used throughout, the provable DT, IAB and GIAB fixed G2 correctly in at least 99.5\% of the epochs at every target. They fixed GE1 likewise in at least 99.9\% on WTZR--WTZZ and GOPE--GOP6, so these models do not distinguish the tests there. To emulate a partly obstructed sky, we therefore also evaluated G2 and GE1 with a cutoff elevation of $25^\circ$ ($n\approx10$ for G2 and 9 for GE1). The true baseline, the true integers and the noise calibration were kept from the $10^\circ$ processing. With this cutoff, 262 G2 epochs with fewer than four GPS satellites were excluded.

\subsection{Success rate}\label{sec:real}

\begin{figure}[t]
\includegraphics[width=\textwidth]{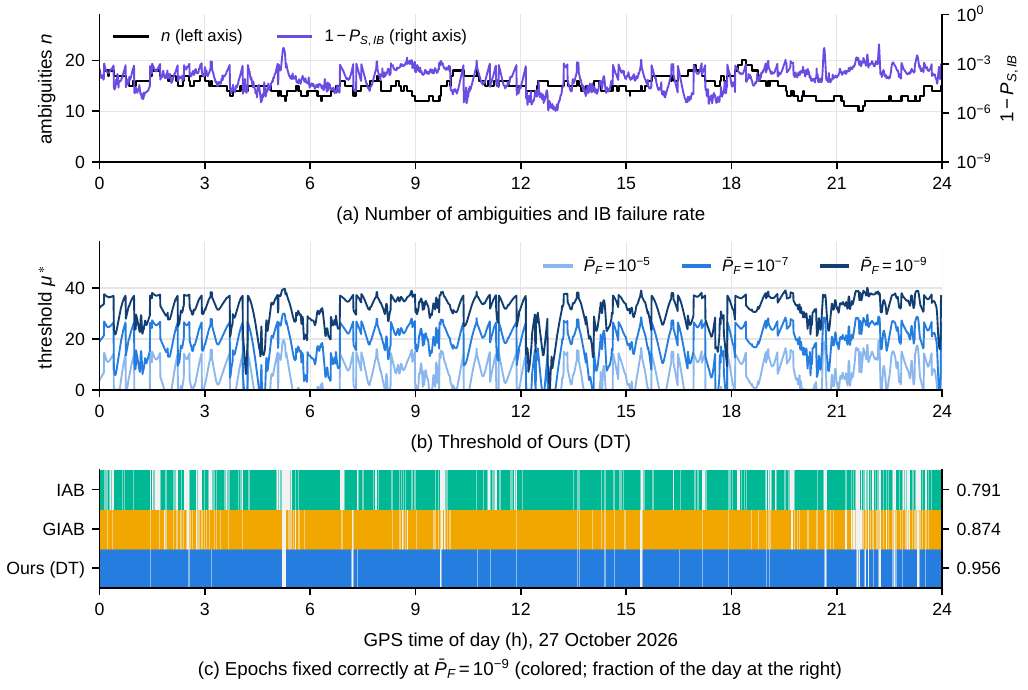}
\caption{One day of GE1 on WTZZ--WTZA (27 October 2026, $10^\circ$ cutoff, 30-s epochs). (a) Number of ambiguities and IB failure rate $1-\PsIB$. (b) Threshold of Ours (DT) for three targets. (c) Epochs fixed correctly at $\Pfb=10^{-9}$ (colored) and their fraction of the day (right)\label{fig:timeseries}}
\end{figure}

Figure~\ref{fig:timeseries} shows one day of GE1 on WTZZ--WTZA with the $10^\circ$ cutoff. The provable DT threshold was recomputed from the covariance of every epoch and changed with the satellite geometry. At $10^{-9}$, the provable DT fixed 95.6\% of the epochs correctly, IAB 79.1\% and GIAB 87.4\%. The provable DT fixed 490 epochs that IAB rejected, and IAB fixed 15 that the DT rejected. No test accepted a wrong integer on this day at this target.

At targets of $10^{-5}$ and below, the provable DT had the highest success rate on every real baseline, or one within 0.05 percentage points of it (Table~\ref{tab:real}). For G1, it had the highest success rate at $10^{-5}$ and below on all four baselines. At $10^{-3}$, IAB was slightly better on the two weaker WTZA baselines, as in the weak simulated models. The strong models showed the same ranking as in simulation. With the $10^\circ$ cutoff, GE1 separated the tests on the two WTZA baselines, and the provable DT exceeded the best bootstrap-based test at $10^{-9}$ by 9.1 and 12.9 percentage points. With the $25^\circ$ cutoff, G2 and GE1 separated the tests on all four baselines. At $10^{-9}$, the provable DT led by 0.3--4.8 percentage points for G2 and by 1.2--6.9 for GE1. For both strong models and both cutoffs, the provable DT had the highest success rate at every target from $10^{-3}$ to $10^{-9}$, or one within 0.05 percentage points of it. Where it was not the highest, the shortfall amounted to at most four epochs.

\begin{table}[t]
\caption{Success rate on the real baselines, single epoch: IAB/GIAB/Ours (DT). G1: GPS L1; GE1: GPS L1 and Galileo E1; G2: GPS L1 and L2. With the $25^\circ$ cutoff, the G2 epochs number 20,124, 20,120, 20,120 and 8484. No failure count of the three tests in these cells exceeded its limit significantly (Sect.~\ref{sec:realfail}), so the best value of each cell at the precision shown is in bold unless all three are equal. ep.: epochs; $\overline{P}_{\mathrm{S,IB}}$: mean IB success rate\label{tab:real}}
\footnotesize
\setlength{\tabcolsep}{7pt}
\begin{tabular}{@{}ccccc@{}}
\toprule
 & \textbf{WTZR--WTZZ} & \textbf{WTZZ--WTZA} & \textbf{WTZR--WTZA} & \textbf{GOPE--GOP6}\\
 & 1.59 m, 20,160 ep. & 1.51 m, 20,156 ep. & 3.06 m, 20,156 ep. & 4.09 m, 8638 ep.\\
\midrule
\multicolumn{5}{c}{\textit{G1, $10^\circ$ cutoff}}\\
$\overline{P}_{\mathrm{S,IB}}$ & 0.973 & 0.871 & 0.897 & 0.910\\
$\Pfb=10^{-3}$ & 0.826/0.826/\textbf{0.847} & \textbf{0.401}/0.342/0.373 & \textbf{0.463}/0.412/0.445 & 0.694/0.678/\textbf{0.697}\\
$10^{-5}$ & 0.614/0.608/\textbf{0.655} & 0.156/0.115/\textbf{0.165} & 0.191/0.143/\textbf{0.195} & 0.433/0.413/\textbf{0.461}\\
$10^{-7}$ & 0.417/0.404/\textbf{0.468} & 0.066/0.036/\textbf{0.070} & 0.086/0.046/\textbf{0.088} & 0.250/0.235/\textbf{0.295}\\
$10^{-9}$ & 0.271/0.262/\textbf{0.327} & 0.028/0.011/\textbf{0.033} & 0.037/0.018/\textbf{0.042} & 0.148/0.131/\textbf{0.183}\\
\midrule
\multicolumn{5}{c}{\textit{GE1, $10^\circ$ cutoff}}\\
$\overline{P}_{\mathrm{S,IB}}$ & 1.0000 & 0.9996 & 0.9994 & 1.0000\\
$\Pfb=10^{-3}$ & 1.000/1.000/1.000 & 1.000/1.000/1.000 & 1.000/1.000/1.000 & 1.000/1.000/1.000\\
$10^{-5}$ & 1.000/1.000/1.000 & 0.996/0.998/\textbf{1.000} & 0.990/0.994/\textbf{0.999} & 1.000/1.000/1.000\\
$10^{-7}$ & 1.000/1.000/1.000 & 0.946/0.971/\textbf{0.994} & 0.919/0.945/\textbf{0.987} & 1.000/1.000/1.000\\
$10^{-9}$ & 1.000/1.000/1.000 & 0.763/0.844/\textbf{0.934} & 0.745/0.771/\textbf{0.900} & 1.000/1.000/1.000\\
\midrule
\multicolumn{5}{c}{\textit{G2, $25^\circ$ cutoff}}\\
$\overline{P}_{\mathrm{S,IB}}$ & 0.9995 & 0.9971 & 0.9983 & 0.9992\\
$\Pfb=10^{-3}$ & 0.998/0.998/\textbf{0.999} & 0.948/0.949/\textbf{0.960} & 0.977/0.976/\textbf{0.986} & \textbf{0.991}/0.990/0.990\\
$10^{-5}$ & 0.983/0.983/\textbf{0.991} & 0.908/0.911/\textbf{0.917} & 0.930/0.933/\textbf{0.944} & 0.960/0.961/\textbf{0.964}\\
$10^{-7}$ & 0.957/0.952/\textbf{0.967} & 0.855/0.858/\textbf{0.879} & 0.890/0.897/\textbf{0.910} & 0.914/0.916/\textbf{0.924}\\
$10^{-9}$ & 0.936/0.932/\textbf{0.939} & 0.784/0.786/\textbf{0.834} & 0.832/0.835/\textbf{0.869} & 0.876/0.879/\textbf{0.886}\\
\midrule
\multicolumn{5}{c}{\textit{GE1, $25^\circ$ cutoff}}\\
$\overline{P}_{\mathrm{S,IB}}$ & 0.9993 & 0.9899 & 0.9880 & 0.9994\\
$\Pfb=10^{-3}$ & 0.992/\textbf{0.993}/\textbf{0.993} & 0.937/0.936/\textbf{0.943} & 0.919/0.915/\textbf{0.927} & 0.997/0.997/0.997\\
$10^{-5}$ & 0.976/0.978/\textbf{0.980} & 0.794/0.787/\textbf{0.822} & 0.765/0.754/\textbf{0.796} & 0.978/\textbf{0.983}/\textbf{0.983}\\
$10^{-7}$ & 0.947/0.954/\textbf{0.959} & 0.621/0.600/\textbf{0.673} & 0.581/0.551/\textbf{0.636} & 0.938/0.949/\textbf{0.955}\\
$10^{-9}$ & 0.909/0.920/\textbf{0.931} & 0.459/0.413/\textbf{0.528} & 0.414/0.363/\textbf{0.481} & 0.873/0.889/\textbf{0.903}\\
\bottomrule
\end{tabular}
\end{table}

\subsection{Failure rate}\label{sec:realfail}

\begin{figure}[t]
\includegraphics[width=\textwidth]{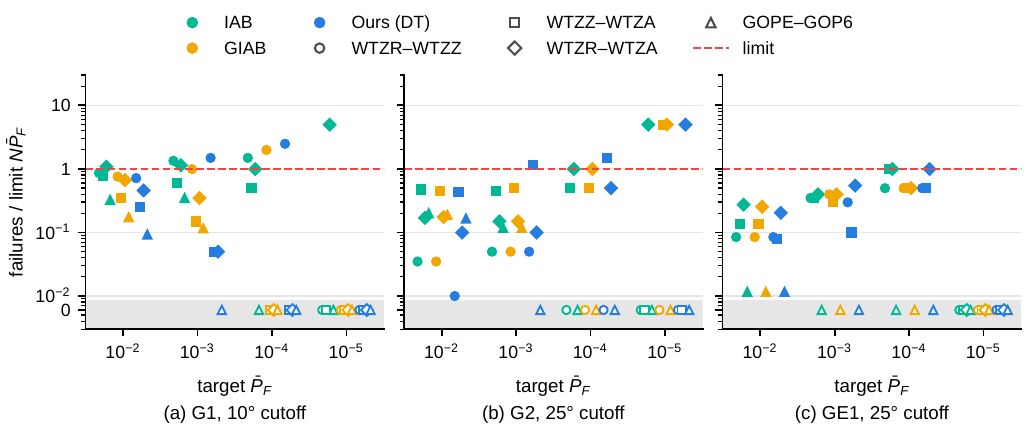}
\caption{Failures on the real baselines relative to the limit $N\Pfb$ for $N$ epochs, with the noise calibrated on the same day. Counts of zero are drawn in the gray band\label{fig:realfail}}
\end{figure}

The real data can check the failure rates only down to about $10^{-4}$ (Fig.~\ref{fig:realfail}; Online Resource~1, Table~S2). In G1, over the three Wettzell baselines (60,472 epochs), the provable DT failed 287, 32 and 5 times at targets of $10^{-2}$, $10^{-3}$ and $10^{-4}$. The targets set upper limits of 605, 60 and 6 failures for these epochs. Below $10^{-4}$, no provable test failed in G1 except IAB once at $10^{-5}$. In the strong models, no provable test failed at $10^{-6}$ or below. With the $10^\circ$ cutoff, their only wrong fix was one GE1 epoch on WTZZ--WTZA, accepted by IAB and GIAB at $10^{-3}$ and $10^{-2}$ and by model-driven IB fixing at $10^{-2}$. Figure~\ref{fig:realfail} therefore omits the strong models with this cutoff. For comparison, the fixed RT with $c=2$ and $c=3$, whose failure rate is not provable, failed in G1 in 0.29--1.24\% and 0.06--0.39\% of the epochs.

The epochs behind these counts are not independent, because successive epochs share multipath, and the GPS geometry and the multipath of a static baseline repeat after one sidereal day. We therefore grouped the failures that lie within 2~min of each other in sidereal time, on any day, into episodes. Each count was then tested against its limit with a compound Poisson model in which the episodes occur independently and have the observed sizes (Online Resource~1, Table~S3). No excess over a target in the strong models, on any single baseline, was significant ($p\ge0.18$).

In G1 on WTZR--WTZZ alone, the provable DT failed 30 times at $10^{-3}$ against 20.2 expected and 5 times at $10^{-4}$ against 2.0. The 30 failures formed only 17 episodes, the largest of which recurred on six of the seven days, so that $p=0.12$. A binomial test, which assumes independent epochs, would give 0.024. The five failures at $10^{-4}$ were separate episodes ($p=0.05$). The first excess is therefore not significant, and the second is marginal. IAB, whose failure rate is exact, exceeded its target on this baseline by similar factors (1.34 and 1.5). Whatever excess there is thus comes from the noise model.

\subsection{Noise calibration and overbounding}\label{sec:realcal}

The excess on WTZR--WTZZ indicates how large a noise overbound is needed. On this baseline, the normalized Mahalanobis distance of the float errors, that is, their squared Mahalanobis distance divided by the number of ambiguities and averaged over the epochs, was 1.016. Its expectation is 1 for a correct noise model, so the calibrated noise was slightly too optimistic. After the calibrated noise was inflated by $\kappa_{\mathrm d}=1.1$, the provable DT failed 9 times at $10^{-3}$ and never at $10^{-4}$. Its success rate at $10^{-9}$ dropped from 0.327 to 0.224 but remained above that of IAB (0.196). This drop agrees with~\eqref{eq:kappa}, by which inflating the noise by 1.1 tightens a target of $10^{-7}$ to about $10^{-8.5}$. There, the uninflated success rate, interpolated between $10^{-8}$ and $10^{-9}$, is 0.358, close to the 0.356 observed with the inflated noise at $10^{-7}$.

\begin{figure}[t]
\includegraphics[width=\textwidth]{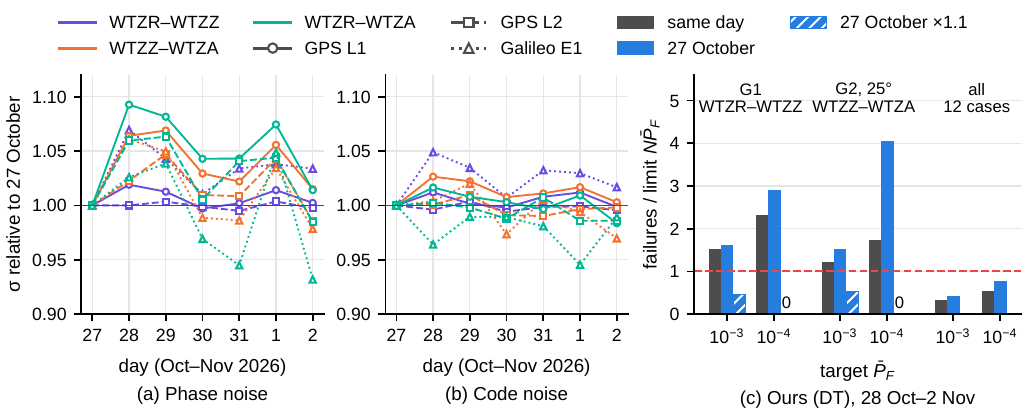}
\caption{Noise calibration on the Wettzell baselines. (a), (b) Zenith standard deviation of phase and code calibrated on each day, relative to 27 October. (c) Failures of Ours (DT) on 28 October to 2 November relative to the limit $N\Pfb$, with the noise of the same day, of 27 October, and of 27 October inflated by 1.1; dashed line: the limit\label{fig:calibration}}
\end{figure}

The noise behind all these results was calibrated on the day to which it was applied. The noise of 27 October was also applied to the following six days of the Wettzell baselines (51,832 epochs). The phase noise calibrated on each of these days differed from it by up to 9\% and the code noise by up to 5\% (Fig.~\ref{fig:calibration}a,b). The success rate of the provable DT changed by at most 4.8 percentage points, and at every target of Table~\ref{tab:real} the same test remained the best.

Calibrating on another day raised the failure counts moderately (Fig.~\ref{fig:calibration}c; Online Resource~1, Table~S4). We summed the failures of the provable DT over the three baselines and the four combinations of model and cutoff in Table~\ref{tab:real}. They rose from 66 to 88 at $10^{-3}$ and from 11 to 16 at $10^{-4}$, against limits of 207 and 21. Only two cases exceeded their limits of 17.3 and 1.7 failures by more than one failure, and both had done so with the calibration of the same day as well. Figure~\ref{fig:calibration}c shows them separately. For G1 on WTZR--WTZZ, the provable DT failed 28 and 5 times (26 and 4 before; $p=0.08$ and 0.06). For G2 with the $25^\circ$ cutoff on WTZZ--WTZA, it failed 26 and 7 times (21 and 3 before; $p=0.24$ and 0.04). Of these 26 failures, 22 fell into the same 9~min of the sidereal day on all six days, when only four GPS satellites were above $25^\circ$. Over all epochs of this case, the normalized Mahalanobis distance of the float errors was 1.37 even with the calibration of the same day, against 1.03 with the $10^\circ$ cutoff. The noise model was therefore too optimistic for this restricted sky. With the noise of 27 October, IAB and GIAB also failed twice at $10^{-5}$ in this case, against 0.17 expected ($p=0.013$). With the noise of 27 October inflated by 1.1, the provable DT failed 8 and 0 times in the first case and 9 and 0 times in the second. Under the compound Poisson test, no excess was significant at the 1\% level, and the factor 1.1 removed those of the provable DT.

\section{Discussion}\label{sec:discussion}

The gain of the provable DT has two sources. The first is the acceptance region, which for the DT is the pull-in region of the ILS solution shrunk by $\mu/(2r_z)$ along each lattice direction (Fig.~\ref{fig:schematic}a). By comparison, the bootstrap-based tests accept inside a box in the conditional coordinates. ILS has the largest pull-in probability of all integer estimators~\citep{teunissen1999optimality}, and the DT keeps the shape of this region. The second source is the tightness of the bound. The union bound is dominated by the few shortest lattice vectors, whose half-spaces overlap little, so it overcounts little (Sect.~\ref{sec:tightness}). As a consequence, the provable threshold depends mainly on the shortest lattice distance $r_{\min}$ and its multiplicity $k$. Setting $k\,\Phi(-(r_{\min}^2+\mu)/(2r_{\min}))=\Pfb$ gives $\mu^\ast\approx2r_{\min}\Phi^{-1}(1-\Pfb/k)-r_{\min}^2$, so the threshold grows with the normal quantile of the target. In our strong models, $\mu^\ast$ had a median of 15 at $10^{-6}$ and 35 at $10^{-9}$. A bootstrap-based test, in contrast, bounds or computes its failure rate per component and cannot exploit this structure.

Each term of the bound has a precedent. The DT term is a shifted version of the half-space term of the ILS union bound. The ellipsoidal IA estimator and the bounds on erasure decoding sum terms of the same kind over a lattice (Sect.~\ref{sec:intro}). Since a correlated integer lattice becomes a general lattice after whitening, the treatment of arbitrary covariances is not new in itself. What has been missing is a bound for a given correlated lattice that is rigorous, computable within an epoch, and inverted for the threshold, together with the RT counterpart. Table~\ref{tab:time} shows that the choice of truncation decides whether such a bound is usable. The theta-product tail exploits the conditional variances that LAMBDA already provides, which is why the number of lattice points it needs hardly grows with the dimension.

For integrity monitoring, the provable threshold turns the probability of a wrong fix from an assumption into a guarantee. Some monitors treat the wrong fix as a fault mode, such as the solution-separation monitor of \citet{zhang2024ppprtk} for precise point positioning--real-time kinematic. Such a monitor can take $\Pfb$ as the prior probability of this fault. The risk allocated to it is then met in every epoch under the Gaussian model.

The guarantee of Theorem~\ref{thm:cert} is only as good as the Gaussian model. Theorem~\ref{thm:overbound} reduces the requirement to an overbound of the covariance, and Equation~\eqref{eq:kappa} prices it. On WTZR--WTZZ, the factor 1.1 removed the excess observed at $10^{-3}$ and $10^{-4}$. Solving~\eqref{eq:kappa} for the observed failure rate gives the effective factor $\kappa_{\mathrm t}/\kappa_{\mathrm d}$ behind this excess. Taken at face value, this factor grew from about 1.03 at $10^{-3}$ to about 1.05 at $10^{-4}$, as heavy tails would cause. Statistically, however, the excess is at most marginally significant (Sect.~\ref{sec:realfail}). Either way, the real data cannot show that a factor of 1.1 suffices at $10^{-9}$. Nor is the calibration itself stable. The phase noise calibrated on the following days differed from that of the first day by up to 9\% (Sect.~\ref{sec:realcal}), which uses up most of such a factor. The overbounding factor must therefore be determined from the tails of independent data, for example with Gaussian-mixture overbounds~\citep{hou2025gmm}.

Several other limitations remain. The real data verify failure rates only down to $10^{-3}$--$10^{-4}$, with epochs that are correlated in time. Smaller targets rest on the Gaussian model and on importance sampling. The experiments cover single epochs on short, static baselines, and the obstructed sky of the real data was emulated by a raised cutoff elevation. The overbounding property was shown for the DT only, because the proof relies on the half-spaces of the DT. Finally, all tests were compared for full fixing only. The nested subsets of partial ambiguity resolution can be bounded in the same way by splitting the budget among the subsets. We compare partial and full fixes by their centimeter-level availability. It is the probability of a correct fix, full or partial, whose baseline has a formal three-dimensional standard deviation of at most 2~cm. For full fixing in the strong models, it equals the success rate. In a preliminary test at $10^{-9}$, partial fixing raised the centimeter-level availability of \mbox{GEC1-p30} from 0.914 to 1.000. That of the other strong models changed by $-2.1$ to $+2.5$ percentage points.

Two extensions are natural. Restricting the union to the Voronoi-relevant vectors, as \citet{zhao2026ffdt} did approximately, would tighten the bound if the covering of the failure event by their half-spaces can be proven for $\mu>0$. Because the bound is explicit in $W$, it can also be maximized over a set of covariances. This would extend the worst-case analysis of \citet{langel2016} from bootstrapping to tests on the ILS solution.

\section{Conclusions}\label{sec:conclusions}

The DT and the RT have been used for decades, but their failure rate could not be guaranteed, because it has no closed form. This article has shown that it can be bounded rigorously by a union of closed-form events over the integer lattice. The infinite remainder is bounded by a product of one-dimensional theta functions. This bound can be inverted for the threshold of every epoch. The resulting DT and RT thresholds satisfy $\Pf\le\Pfb$ as a theorem under the Gaussian model, and for the DT the guarantee survives any overbounding of the covariance. Importance sampling showed that the bound is nearly tight down to $10^{-9}$ in three of the four strong models. At targets of $10^{-5}$ and below, the provable DT achieved the highest mean success rate of all provable tests in the strong simulated models. On four real baselines, also with dual-frequency and dual-system models, it was the best of the tests compared or within 0.05 percentage points of the best. At $10^{-9}$, it exceeded the best bootstrap-based test by 3--25 percentage points on average in simulation and by up to 13 on real data. With a budget of $10^4$ lattice points, its threshold takes well under a second per epoch. For high-integrity ambiguity resolution, the DT can thus meet the target provably and still achieve a high success rate. Future work will determine the noise overbound that its guarantee requires.

\backmatter

\bmhead{Supplementary information}
Online Resource~1 lists the simulated success rates of all six models and the failure counts on the real baselines with their limits. It also gives the significance tests of these counts and the results of the provable DT with the noise calibrated on another day.

\bmhead{Acknowledgements}
We thank the International GNSS Service and the EUREF Permanent GNSS Network for providing the GNSS data used in this study, and the German Federal Agency for Cartography and Geodesy for providing access to them. This research was funded by the Coal-Major Project under grant number 2025ZD1700803, the Key Research and Development Program of Hubei Province under grant number 2025BAB023, the Major Science and Technology Project of Jiangsu Province under grant number BG2024003, the National Natural Science Foundation of China (NSFC) under grant numbers 42671550 and 42474060, the Natural Science Foundation of Hubei Province under grant number 2024AFD403, and the Central Government Guided Local Science and Technology Development Fund Projects under grant number 2025CSA003.

\section*{Statements and Declarations}

\bmhead{Funding}
This research was funded by the Coal-Major Project under grant number 2025ZD1700803, the Key Research and Development Program of Hubei Province under grant number 2025BAB023, the Major Science and Technology Project of Jiangsu Province under grant number BG2024003, the National Natural Science Foundation of China (NSFC) under grant numbers 42671550 and 42474060, the Natural Science Foundation of Hubei Province under grant number 2024AFD403, and the Central Government Guided Local Science and Technology Development Fund Projects under grant number 2025CSA003.

\bmhead{Competing interests}
The authors declare no competing interests.

\bmhead{Author contributions}
Conceptualization: Fei Yin, Liang Chen, Jingbin Liu and Ruizhi Chen; Methodology: Fei Yin; Software: Fei Yin; Validation: Fei Yin; Formal analysis: Fei Yin; Investigation: Fei Yin; Resources: Xiaodong Gong; Data curation: Fei Yin; Writing -- original draft: Fei Yin; Writing -- review and editing: Liang Chen, Jingbin Liu, Xiaodong Gong and Ruizhi Chen; Visualization: Fei Yin; Supervision: Liang Chen, Jingbin Liu and Ruizhi Chen; Project administration: Liang Chen; Funding acquisition: Liang Chen and Jingbin Liu. All authors read and approved the final manuscript.

\bmhead{Data availability}
The GNSS observations of the International GNSS Service and the EUREF Permanent GNSS Network, and the merged broadcast ephemerides of the International GNSS Service, are available from the data center of the German Federal Agency for Cartography and Geodesy, \url{https://igs.bkg.bund.de}. The code and the scripts that reproduce all figures and tables will be made available upon publication.

\bmhead{Use of AI}
During the preparation of this manuscript, the authors used Anthropic Claude Opus to polish the language of the main manuscript, to write the data visualization scripts for the figures, and to derive the proofs of Lemma~\ref{lem:rt} (Sect.~\ref{sec:union}), Lemma~\ref{lem:tail} (Appendix~\ref{app:tail}) and Theorem~\ref{thm:overbound} (Appendix~\ref{app:overbound}). The authors reviewed and edited the output and take full responsibility for the content of this manuscript.

\begin{appendices}

\section{Proof of Lemma~\ref{lem:tail}}\label{app:tail}

For $r_z>R$ and $0<t<a$, $e^{-ar_z^2}=e^{-(a-t)r_z^2}e^{-tr_z^2}\le e^{-(a-t)R^2}e^{-tr_z^2}$, so
\begin{equation}
\sum_{r_z>R}e^{-ar_z^2}\le e^{-(a-t)R^2}\sum_{z\in\Z^n}e^{-tr_z^2}.
\end{equation}
By~\eqref{eq:cond}, $e^{-tr_z^2}=\prod_ie^{-t(z_i-\gamma_i)^2/D_i}$, where $\gamma_i$ depends only on $z_{i+1},\dots,z_n$. For any $s>0$ and $\gamma\in\R$, Poisson summation gives
\begin{equation}
\sum_{j\in\Z}e^{-s(j-\gamma)^2}=\sqrt{\frac{\pi}{s}}\sum_{k\in\Z}e^{-\pi^2k^2/s}\cos(2\pi k\gamma)\le\sqrt{\frac{\pi}{s}}\sum_{k\in\Z}e^{-\pi^2k^2/s}=\theta(s),
\end{equation}
where the last equality is the same identity at $\gamma=0$. Summing first over $z_1$ with $z_2,\dots,z_n$ fixed bounds the innermost sum by $\theta(t/D_1)$, independently of $\gamma_1$. Repeating this for $z_2,\dots,z_n$ gives $\sum_{z}e^{-tr_z^2}\le\prod_i\theta(t/D_i)$. \hfill$\square$

\section{Proof of Theorem~\ref{thm:overbound}}\label{app:overbound}

\emph{Failure rate.} The inclusion of the failure event in $\bigcup_{z\ne0}H_z$ in the proof of Lemma~\ref{lem:dt} does not depend on the distribution of $x$. Under $x\sim\mathcal N(0,Q_{\mathrm t})$, $z^\top Wx$ is Gaussian with zero mean and variance $v_z=z^\top WQ_{\mathrm t}Wz\le z^\top WQWz=r_z^2$, because $Q_{\mathrm t}\preceq Q$ implies $WQ_{\mathrm t}W\preceq WQW=W$. Since $\mu\ge0$, the threshold $(r_z^2+\mu)/2$ is nonnegative, so $\Pr(H_z)=\Phi(-(r_z^2+\mu)/(2\sqrt{v_z}))\le\Phi(-(r_z^2+\mu)/(2r_z))$. Every term of $U_{\mathrm{DT}}(\mu^\ast)$, and hence of $\ub_{\mathrm{DT}}(\mu^\ast)$, is therefore an upper bound on the corresponding true probability.

\emph{Success rate.} The DT accepts the correct integer if and only if $\nrm{x-z}^2-\nrm{x}^2\ge\mu$ for all $z\ne0$. Because $z$ and $-z$ both occur, this set is $A=\bigcap_{z\ne0}\{x:|z^\top Wx|\le(r_z^2-\mu)/2\}$, which is convex and symmetric about the origin. Write the model error as $x_{\mathrm m}=x_{\mathrm t}+e$ with $e\sim\mathcal N(0,Q-Q_{\mathrm t})$ independent of $x_{\mathrm t}$. By Anderson's theorem~\citep[Corollary~3]{anderson1955}, $\Pr(x_{\mathrm t}+e\in A)\le\Pr(x_{\mathrm t}\in A)$, so the success rate under the model is a lower bound on the true one. For $\mu=0$, $A$ is the ILS pull-in region and this is the argument of \citet{teunissen2000precision}. \hfill$\square$

\end{appendices}

\end{document}